\documentclass[aps,prl,reprint,floatfix,amsmath,amssymb,nofootinbib]{revtex4-2}
\usepackage{graphicx}
\usepackage{xcolor}
\usepackage[colorlinks=true,allcolors=blue!45!black]{hyperref}
\hypersetup{pdftitle={A Nonthermal Frequency Scale for Gravitational-Wave Reflection by Kerr Black Holes},pdfauthor={J. Abedi}}
\newcommand{\R}{\mathcal R}
\newcommand{\ii}{\mathrm i}
\newcommand{\dd}{\mathrm d}
\newcommand{\im}{\operatorname{Im}}

\begin{document}
\title{A Nonthermal Frequency Scale for Gravitational-Wave Reflection by Kerr Black Holes}
\author{Jahed Abedi}
\email{jahed.abedi@bimsa.cn}
\affiliation{Beijing Institute of Mathematical Sciences and Applications (BIMSA),
Huairou District, Beijing 101408, P. R. China}
\begin{abstract}
For a Schwarzschild black hole, the energy reflected at high frequency falls exponentially on the Hawking scale. Rotation
breaks this link. For the dominant gravitational mode of a Kerr hole at fixed spin $0<j<1$, we derive
a reflected energy fraction $\propto(M\omega)^{-5}e^{-\omega/T_\infty}$, with
$T_\infty^{-1}=4M[3\pi/2+j+\arccos j/\sqrt{1-j^2}]$, four times the depth of $r=-ia$ in the complex tortoise coordinate. $T_\infty$ stays finite as the Hawking temperature $T_H$ vanishes. At $j=0.998$, with rate and power
left free, the fitted decay scale of the reflected energy is $7.87\,T_H$, as predicted, and energy ratios of modes through $(5,5)$ test the amplitudes.
\end{abstract}
\maketitle

A black hole reflects part of an incoming wave even when the wavelength is much shorter than its gravitational radius. For
Schwarzschild, the reflected energy fraction of scalar and gravitational waves at fixed multipole falls as $e^{-8\pi M\omega}$~\cite{Sanchez1976,Rosu1994,BIL2018},
so its decay scale happens to equal the Hawking temperature $T_H=1/(8\pi M)$. Rotation seems at first to keep this link. Just
above the superradiant threshold, near-extremal Kerr scattering has a band with an almost exactly thermal slope, and finite-band
fits to ringdown spectra recover $T_H$ there~\cite{StarobinskiiChurilov1974,TeukolskyPress1974,Oshita2023,BertiReview2026}. A
wave held near that threshold as the spin grows, however, never reaches high frequency at fixed spin, so the band says little
about the asymptotic tail.

Which scale controls the tail matters beyond scattering theory. Models of gravitational-wave echoes take the surface gravity as
the scale of a Boltzmann reflectivity near a quantum horizon~\cite{OshitaWangAfshordi2020,WangOshitaAfshordi2020,Abedi2023GW190521,Abedi2025Echoes,AbediWindow2026},
and an analytic echo model uses it in an interpolation for the reflection by the exterior barrier~\cite{Maggio2019}. The surface
gravity also sets the decay of the horizon modes allowed by regularity at the future horizon~\cite{AbediAfshordi2026} and of the
direct wave seen after merger~\cite{OshitaMaChenYang2025,Lu2026Nature}, and these signals reach us through the same barrier. In
a capped near-horizon throat, the barrier imposes its own greybody cutoff, with a scale fixed by the barrier rather than by a
surface gravity~\cite{Abedi2026Throat}. Here we ask the question directly for Kerr: which scale governs the energy that a Kerr
barrier reflects at asymptotically high frequency?

\begin{figure*}[t]
\includegraphics[width=\textwidth]{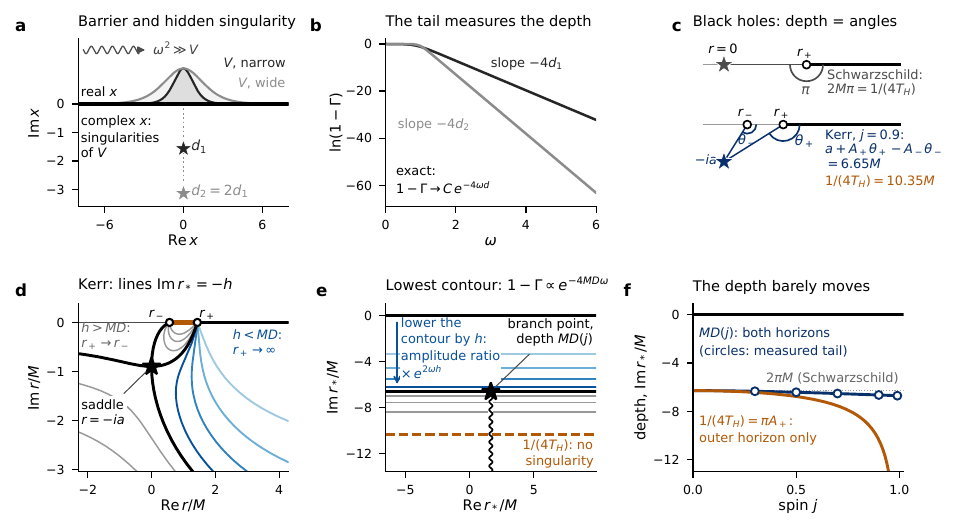}
\caption{How a complex depth enters real-frequency reflection. (a,b)~For the barrier $V_0\,\mathrm{sech}^2(x/w)$ the nearest
poles lie at depth $d=\pi w/2$. The exact reflected fraction is $b/[b+\sinh^2(\pi w\omega)]$ with
$b=\cosh^2(\pi\sqrt{V_0w^2-1/4})$ (here $V_0=1$, $w=1,2$)~\cite{KuntzPT,BoonsermVisser2011,AbediArfaei2014}. It approaches $4b e^{-4\omega d}$,
so doubling the width doubles the magnitude of the log slope. (c)~The angles under which a point is seen from the two horizons,
weighted by $A_\pm$ of Eq.~\eqref{eq:tortoise}, give its depth: $2\pi M$ for $r=0$ in Schwarzschild, and $6.65M$ for $r=-ia$ in
Kerr at $j=0.9$. (d)~Level curves $\im r_*=-h$ for contour depths $h$; the critical curve crosses itself at $r=-ia$. (e)~The
same lines in the $r_*$ plane. Lowering the contour by $h$ raises the reflected-to-incident amplitude ratio by $e^{2\omega h}$ until
the contour meets the image of $-ia$ (star), which sets the exponential factor in Eq.~\eqref{eq:model}. The dashed line lies at
the thermal depth $1/(4T_H)$. (f)~Depths across spins. Circles come from power-corrected, scaled-contour fluxes at $2M\omega=700$
and $1000$. Plotting script written with AI assistance (see AI Use Disclosure).}
\label{fig:mechanism}
\end{figure*}

\begin{figure*}[t]
\includegraphics[width=.92\textwidth]{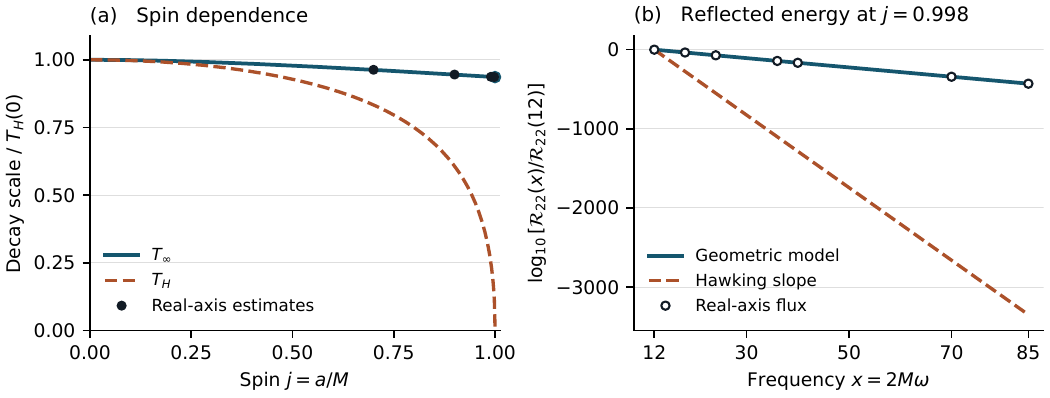}
\caption{(a)~Decay scales in units of the Schwarzschild Hawking temperature $T_H(0)=1/(8\pi M)$. The circles show
$4\pi/\widehat B$, the scale fitted to real-axis fluxes with both the exponential rate and the power left free
(Table~\ref{tab:fit}); the two highest spins nearly coincide. (b)~Energy reflected at $j=0.998$ relative to its value at
$x=2M\omega=12$, for the seven real-axis fluxes. Both lines start at that point. The solid line is Eq.~\eqref{eq:model}; the
dashed line continues a constant slope $-1/T_H$. (AI-assisted plotting script.)}
\label{fig:scales}
\end{figure*}

We send in a single gravitational mode $(s,\ell,m)=(-2,\ell,m)$, impose ingoing boundary conditions at the horizon, and ask how
much energy returns to infinity as $\omega\to+\infty$. We write $\R_{\ell m}=1-\Gamma_{\ell m}$ for this fraction, $M$ for the mass
and $j=a/M$ for the dimensionless spin, and use units $G=c=\hbar=k_B=1$, so that temperatures are frequencies. Figure~\ref{fig:mechanism}
shows the idea, known for static black holes~\cite{BIL2018}: the distance of a singularity from the real axis, in a suitable
complex coordinate, sets an exponential decay rate. Our prediction for the decay scale is
\begin{equation}
 T_\infty=\frac{1}{4MD(j)},\qquad
 D(j)=\frac{3\pi}{2}+j+\frac{\arccos j}{\sqrt{1-j^2}} .
 \label{eq:scale}
\end{equation}
Between $j=0$ and $j\to1^-$, $T_\infty$ falls by only $6.4\%$, while $T_H$ falls to zero. Direct calculations of the reflected
energy separate the two scales even where the reflected fraction is below $10^{-500}$ (Fig.~\ref{fig:scales}). A fraction
this small will never be measured. The tail matters for what sets its rate: not the temperature of the horizon but a complex
point of the Kerr geometry, which also enters the spectrum of highly damped quasinormal modes (QNMs) and controls the
convergence of QNM sums. We call $T_\infty$ a temperature only because it plays the role of one in an exponential slope.

\textit{Which part of the complex geometry enters the flux?}---Let $\sigma=\sqrt{1-j^2}$, $\vartheta=\arccos j$,
$r_\pm=M(1\pm\sigma)$, $\Delta=(r-r_+)(r-r_-)$ and $A_\pm=2Mr_\pm/(r_+-r_-)$. The tortoise coordinate that is real on the
exterior satisfies
\begin{align}
 r_*'&=(r^2+a^2)/\Delta,\nonumber\\
 r_*&=r+A_+\ln\frac{r-r_+}{2M}-A_-\ln\frac{r-r_-}{2M}.
 \label{eq:tortoise}
\end{align}
For $0<j<1$ the derivative has a simple zero at $-ia$, where
$r_*(r)-r_*(-ia)=-(r+ia)^2/(2M)+O((r+ia)^3/M^2)$. The map $r\mapsto r_*$ is regular there; its inverse $r(r_*)$ has a
square-root branch point.

Continue Eq.~\eqref{eq:tortoise} below the horizons without winding. At $-ia$ the two logarithms have arguments
$-3\pi/4\mp\vartheta/2$, and $|r_\pm+ia|^2=2Mr_\pm$. Writing the two conjugate critical values as $r_*(\pm ia)=U\pm\ii d$, we find
\begin{align}
 U&=\tfrac12\left(A_+\ln\frac{r_+}{2M}-A_-\ln\frac{r_-}{2M}\right),\nonumber\\
 d&=a+\tfrac{3\pi}{4}(A_+-A_-)+\tfrac{\vartheta}{2}(A_++A_-)
    =MD(j).
 \label{eq:parts}
\end{align}
An incident wave continued to the lower point and returned on the reflected branch picks up, for positive real $\omega$, the factor
\begin{equation}
 \left|e^{-2\ii\omega r_*(-ia)}\right|^2=e^{-4\omega d}.
 \label{eq:phase}
\end{equation}
At $j=0.9$ the optical depth in Fig.~\ref{fig:mechanism}(c)--(e) is $6.65M$, whereas $1/(4T_H)=10.35M$. A real shift of the
origin of $r_*$ only moves the star in panel (e) sideways: $U$ enters the phase, and the depth $d$ is what survives in the
reflected energy.

The same point appears in work on highly damped QNMs, and it helps to be precise about the overlap. Keshet
and Ben-Meir, following Keshet and Neitzke~\cite{KN2008}, found the oblate sector and its horizon-spaced QNM poles, and already computed a reflected amplitude, by matching
transmission and reflection amplitudes along a contour at large negative imaginary frequency~\cite{KBM2014}. Their oblate angular asymptotics cancels the quadratic term of the
separation constant and leaves the same optical momentum $\omega r_*'$. Arnaudo and Withers identify $\pm ia$ as turning points
[after their Eq.~(50)], use the full complex critical value [Eq.~(51)] and the real exterior bounce radius
$r_*(r_{\rm bounce})=U$ [Eq.~(57)], and test residues of the Green function at QNM poles [Eq.~(58)]; the oblate optical points thus already control the convergence
of a QNM representation~\cite{AW2026}. Ciattaglia, Kuntz, and Barausse independently obtain the same oblate bounce radius and add the dependence of the mode amplitudes on polar angle~\cite{CKB2026}. What is new here is the absolute, flux-normalized reflectivity at positive real frequency. The
difference from our question is already visible in Eqs.~(13)--(14) of Ref.~\cite{KBM2014}. With $H$ the horizon monodromy
factor and $P$ the exponential of the turning-point action on their contour, the reflected-to-incident amplitude is
$\ii P/(H+P-1)$. The pole condition $H=1-P$ fixes the spacing of the highly damped modes as $P\to0$, while the reflected
amplitude keeps $P$ in its numerator. A residue involves the frequency derivative of a Wronskian at a pole; the flux involves a
ratio of incoming and outgoing amplitudes at positive real frequency, and continuing an asymptotic formula from one frequency
direction to the other requires control of its Stokes coefficients. Equation~\eqref{eq:phase} therefore only fixes the
candidate exponential. To identify it in the flux one must also match the local amplitude to the physical boundary conditions.

The Schwarzschild value follows from $D(0)=2\pi$. In the order of limits used here, high frequency first at fixed $j$ and then
$j\to1^-$, Eq.~\eqref{eq:scale} gives $T_\infty\to[(6\pi+8)M]^{-1}$, whereas $T_H=\sigma/[4\pi M(1+\sigma)]$ vanishes. The
ordering holds for every $0<j<1$: with $j=\sin\theta$,
$(T_H^{-1}-T_\infty^{-1})/(4M)=(\pi/2+\theta)/\cos\theta-\pi/2-\sin\theta>0$, because $\cos\theta<1$ and $\sin\theta<\theta$.

For static black holes, Basha, Itzhaki, and Liram showed that the curvature singularity sets the decay rate: the scalar
reflection amplitude falls as $e^{-(T_H^{-1}-T_-^{-1})\omega/2}$, where $T_-$ is the temperature of the inner horizon, if any,
so the energy rate $T_H^{-1}-T_-^{-1}$ is four times the depth of $r=0$~\cite{BIL2018}. Charge alone thus separates the
reflection scale from $T_H$: on Reissner--Nordstr\"om $T_H^{-1}-T_-^{-1}=8\pi M$, the Schwarzschild value. With the two Kerr
horizons the same combination is again $4\pi(A_+-A_-)=8\pi M\simeq25.13M$, at every spin. Rotation does more, because it
moves the critical point of $r_*$ from $r=0$ to $r=-ia$: $4MD(j)$ is $26.10M$ at $j=0.7$ and $26.84M$ at $j=0.998$, between
the static value and their bound $1/T_H$. In the units of Table~\ref{tab:fit} the static value is $4\pi\simeq12.566$; the
fitted rates lie $3.8\%$ to $6.8\%$ above it.

\textit{From the local connection to reflected energy.}---For large positive $c=a\omega$ the oblate separation eigenvalue is
$A_{s\ell m}=-c^2+2qc+O(1)$ with integer $q$~\cite{CO2005,COW2019}. Put $\kappa=s/2-(q-m)/4$. Rescaling the radial Teukolsky
function $R(r)$ to $\psi=\Delta^{s/2}\sqrt{r^2+a^2}R$ gives a wave equation in $r_*$. Near the branch point, with
$\delta=r_*-r_*(-ia)$ and $\omega\delta$ held fixed, it becomes
\begin{equation}
 \psi''+\left(\omega^2+\frac{2\ii\kappa\omega}{\delta}
                      +\frac{3}{16\delta^2}\right)\psi=0,
 \label{eq:local}
\end{equation}
where primes now denote tortoise derivatives. In $z=2\ii\omega\delta$ this is Whittaker's equation with $\mu=1/4$. Continuing
it clockwise around the branch point and using the duplication formula gives the squared local mixing coefficient
$|\beta/\alpha|^2=2^{1-4\kappa}\pi/\Gamma(1/2-2\kappa)^2$~\cite{DLMF}. Co-rotating modes $\ell=m\ge2$ have $q=m-3$, so
$\kappa=-1/4$ and the multiplier is $4\pi$.

Let $Y_{\rm in}$ and $Y_{\rm out}$ be the incident and reflected coefficients of the horizon-ingoing solution in the radial
Teukolsky basis. The energy fraction is then $|C|^2|Y_{\rm out}/Y_{\rm in}|^2/(256\omega^8)$, where $C$ is the
Teukolsky--Starobinsky constant~\cite{Teukolsky1972,TeukolskyPress1974}, and on the co-rotating sequence
$|C|^2\sim144M^2\omega^2$~\cite{CTdC2021}. The outer waves carry a transport phase $F$, generated by the terms of the radial
potential linear in $\omega$ (End Matter). Near the branch point $F=\ii\kappa\ln\delta+F_{\rm b}+o(1)$. The logarithm contributes
$(2\omega)^{-4\kappa}$ to the squared amplitude, so the flux factor supplies $\omega^{-6}$, transport supplies $\omega^{+1}$, and
every co-rotating mode should share the power $\omega^{-5}$. On this sequence, in units $M=1$,
$\im F_{\rm b}=jm\vartheta/(2\sigma)-(5/2)\ln(2j)-(1/4)\ln2$. Multiplying $e^{4\im F_{\rm b}}$ by the local multiplier, the transport
power and the flux factor, and restoring $M$, we obtain
\begin{equation}
 \R^{(0)}_{22}
 =\frac{9\pi}{4096j^{10}}e^{4j\vartheta/\sigma}
    (M\omega)^{-5} e^{-4MD(j)\omega}
 \label{eq:model}
\end{equation}
for the dominant mode, as $\omega\to+\infty$ at fixed $0<j<1$. Each co-rotating mode $\ell=m$ has its own local prediction,
$\R^{(0)}_{mm}=\R^{(0)}_{22}e^{2(m-2)j\vartheta/\sigma}$. Because of the factor $j^{-10}$, Eq.~\eqref{eq:model} cannot be continued to
$j=0$, and the finite value of $T_\infty$ at $j\to1$ is a limit taken after $\omega\to\infty$.

For the physical $(2,2)$ wave, with the large-frequency expansion of the angular eigenvalue~\cite{COW2019,CTdC2021} as input,
the Supplemental Material~\cite{SM} gives $\R_{22}/\R^{(0)}_{22}=1+O_j((M\omega)^{-1/3})$.
The proof continues the unit incident, unit outgoing and horizon-ingoing solutions
to a common point near $r=-ia$ and bounds both their values and their first
derivatives after the transport factors are removed. The Wronskian bound in
the End Matter transfers that error to the reflected energy. The real-frequency
calculations below test the rate and the absolute normalization.

\begin{figure*}[t]
\includegraphics[width=.92\textwidth]{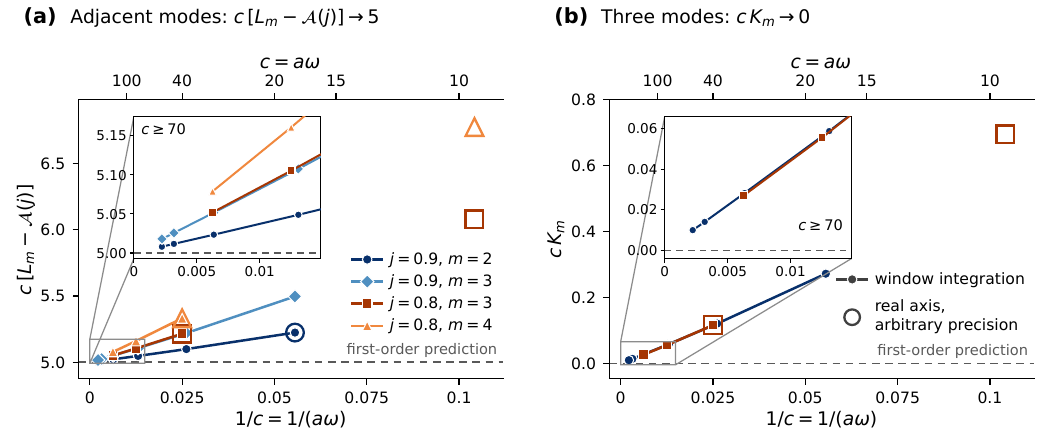}
\caption{(a)~Adjacent co-rotating modes and (b)~their second log difference, against $1/c$ (top axis: $c=a\omega$). Dashed lines
show the first-order predictions, 5 and 0. Filled symbols come from a complex integration window around the optical point, and
open symbols from the real-axis equation in arbitrary precision; where both exist ($c=18$ and $40$) the plotted ordinates differ by at most $2\times10^{-4}$.
Insets enlarge $c\ge70$. The $j=0.9$ real-axis value at $c=4.5$ lies outside the displayed range. (AI-assisted plotting script.)}
\label{fig:modes}
\end{figure*}

\textit{Measuring the exponent without prescribing it.}---We integrated the horizon-ingoing solution along real $r$, starting
from a Frobenius series at the horizon and matching two large-radius solutions through Wronskians. The angular eigenvalue came
from Leaver's continued fraction~\cite{Leaver1985}. Because the reflected amplitude is computed directly, a tiny reflected signal
survives even when the transmitted energy rounds to unity at ordinary precision. Let $x=2M\omega$ and $y(x)=\ln\R_{22}$. We fit
$y=u-Bx-p\ln x$ to three frequencies with all three parameters free. For $x_i<x_j$ put $s_{ij}=[y(x_i)-y(x_j)]/(x_j-x_i)$ and
$g_{ij}=\ln(x_j/x_i)/(x_j-x_i)$; eliminating $u$ and $p$ gives
\begin{equation}
 \widehat B=\frac{s_{23}g_{12}-s_{12}g_{23}}{g_{12}-g_{23}},
 \qquad \widehat p=\frac{s_{12}-s_{23}}{g_{12}-g_{23}} .
 \label{eq:fit}
\end{equation}
The fit uses only frequencies and unscaled fluxes. Three points fix three parameters exactly, so we test its sensitivity in two
other ways: by changing the frequencies, and by predicting a fourth point.

\begin{table}[t]
\caption{Finite-window estimates from Eq.~\eqref{eq:fit} applied to real-axis fluxes. The wide triplet is $(20,40,85)$, with 24
replacing 20 at $j=0.998$; the high triplet is $(40,70,85)$. Fluxes for $j\le0.99$ come from earlier runs of the same solver. The last two columns give the geometric and the Hawking predictions
for $B$.}
\label{tab:fit}
\begin{ruledtabular}
\begin{tabular}{cccccc}
$j$&$\widehat B_{\rm wide}$&$\widehat B_{\rm high}$&$\widehat p_{\rm high}$&$2D(j)$&$1/(2MT_H)$\\
\hline
0.700 &13.0438&13.0492&5.37&13.0523&15.0814\\
0.900 &13.2890&13.2921&5.26&13.2942&20.6978\\
0.990 &13.4069&13.4096&5.23&13.4115&50.8235\\
0.998 &13.4182&13.4203&5.22&13.4221&105.6788\\
\end{tabular}
\end{ruledtabular}
\end{table}

At all four spins the high-triplet rate lies within $2.4\times10^{-4}$ of $2D(j)$ in relative terms (Table~\ref{tab:fit}). The
fitted powers are $5.22$--$5.37$ for the high triplet and $5.35$--$5.70$ for the wide one; their distance from five shows how
large the unresolved subleading terms still are at these frequencies. Most of the small deficit in $\widehat B$ is the first
correction discussed below. Subtracting its predicted value $37/(12c)$, $c=jx/2$, before fitting brings the high-triplet rate
within $(1.5$--$6.4)\times10^{-5}$ of $2D(j)$ and the power to $5.02$--$5.08$. The wide fits predict the omitted $y(70)$ within
$0.019$ in natural-log units at all four spins. These are finite-window checks, and we assign no statistical error to a
three-point interpolant.

The separation is largest at $j=0.998$. There the high-triplet fit gives $\widehat T/T_H=[1/(2MT_H)]/\widehat B=105.6788/13.4203
\simeq7.87$, while Eq.~\eqref{eq:scale} gives $T_\infty/T_H=105.6788/13.4221\simeq7.87$. We computed seven real-axis fluxes between
$x=12$ and 85. Raising the precision from 154--606 to 186--638 decimal digits, enlarging the matching radius by 20\% and
shortening the Taylor step together changed every $\ln\R_{22}$ by less than $2\times10^{-114}$. Evaluating the same solution through the
flux transmitted into the horizon, a test of flux conservation, agrees within $4\times10^{-101}$. A separately implemented solver,
which integrates on complex contours displaced toward the optical point, agrees within $1.3\times10^{-8}$ and $1.8\times10^{-6}$ for its
two settings. These checks concern the fluxes themselves; the larger
uncertainty in the decay rate comes from the finite frequency range. Between the two ends of that range the reflected energy
falls by 430 decimal orders of magnitude, whereas a Hawking slope from the same starting point would give 3350. At $x=85$ we find
$\ln\R_{22}=-1160.51394$, against $-1160.58820$ from Eq.~\eqref{eq:model}, so $\R_{22}/\R^{(0)}_{22}=1.077$. This tests the absolute
normalization, which the anchored curves of Fig.~\ref{fig:scales}(b) do not.

A harder test lets the power absorb an incorrect exponential. At $j=0.998$ we fix $B$ to each prediction in turn and fit $u$ and
$p$ to the endpoints $x=40$ and 85. At the withheld, interpolated point $x=70$ the geometric rate misses the log flux by $0.00618$. With the Hawking rate the
power-law factor would have to grow as $x^{5502.6}$, and the fit still misses by $314.5$, about 137 decimal orders of magnitude. This comparison tests the shape of the spectrum and leaves its normalization aside.

At higher frequencies a displaced integration window factors out $e^{-2Dx}$ to control the dynamic range. After the predicted
power $x^{-5}$ is removed, the endpoint slopes over $700\le x\le1000$ agree with the geometric rate to $2.7\times10^{-6}$ in
relative terms at five spins between $0.3$ and $0.99$. Since this method inserts the depth, it is a consistency test of the scaled
solution; Table~\ref{tab:fit} uses fluxes obtained without it. A separately implemented radial solver, which reproduces our
arbitrary-precision values at $j=0.998$ for $x=85$ and 160, extends the unscaled fluxes to $x=1000$. A free three-point fit at
$x=(320,700,1000)$ gives $\widehat B=13.42210$, within $1.3\times10^{-6}$ of $2D(j)$, and $\widehat p=5.02$.

\textit{An amplitude test across modes.}---Taking the ratio of fluxes for different incident modes at the same spin and
frequency removes the exponential altogether. For the co-rotating sequence write $\R_m=\R_{mm}$ and $L_m=\ln(\R_{m+1}/\R_m)$. Only
the first term of $\im F_{\rm b}$ depends on $m$, and it enters the flux as $e^{4\im F_{\rm b}}$, so the leading prediction is
$L_m\to\mathcal A(j)=2j\vartheta/\sigma$. The formal first correction to $\ln(\R_m/\R_m^{(0)})$ is $b_1^{\rm pred}(m)/c$ with
$b_1^{\rm pred}(m)=5m-83/12$; for $m=2$ its outer and local parts are $3/2+19/12=37/12$. At $j=0.998$ and $x=85$, adding
$37/(12c)$ to Eq.~\eqref{eq:model} reduces the log residual from $0.07426$ to $0.00156$. On the extended grid $c\ln(\R_{22}/\R^{(0)}_{22})$ falls from $3.1496$ at $x=85$ to $3.0882$ at $x=1000$, against
$37/12=3.0833$. We treat $37/12$ as a formal coefficient: proving that it is the physical one would require a matching error
$o(1/c)$ after its subtraction at fixed spin.

Because $b_1^{\rm pred}$ grows by 5 from one mode to the next, the formal predictions plotted in Fig.~\ref{fig:modes} are
$c(L_m-\mathcal A)\to5$ and $cK_m\to0$, with $K_m=L_{m+1}-L_m$. At $j=0.8$ and $x=100$ the predicted adjacent log ratio through
first order is $1.84100$ for either pair. The real-axis fluxes give $L_3=1.84641$ and $L_4=1.84931$, so $\R_5\R_3/\R_4^2=1.00291$.
This near equality tests three separately integrated gravitational modes up to $(5,5)$; it would be exact if the successive
reflected energies formed a geometric sequence.

A thermal band and a nonthermal tail can therefore live in the same classical observable, in two different experiments. Near
extremality the throat calculation holds $(\omega-m\Omega_H)/(2\pi T_H)$ fixed, with $\Omega_H=a/(2Mr_+)$; this is the regime of
the near-thermal finite band found in earlier work~\cite{TeukolskyPress1974,HSS2010,Oshita2023,Oshita2024}. At fixed spin and
large positive frequency, the same wave equation instead sees a complex optical depth. That depth predicts the decay rate, and the
local scattering amplitude together with the gravitational flux factor predicts how the returning energy is shared among modes.
For the dominant mode the three physical boundary conditions select the local
connection with a controlled relative error. Resolving the first correction in the
physical flux requires a sharper estimate.

\raggedbottom
\begin{acknowledgments}
\interlinepenalty=10000
\textit{Acknowledgments.}---The author thanks the developers of Lean~4 and mathlib for the tools used to verify the temperature
ordering, the Wronskian bounds and scalar integral estimates~\cite{Lean4Software,MathlibSoftware}. SymPy checked the
radial identities, the local solutions and the algebra of the formal first correction~\cite{SymPySoftware}. FLINT, through
python-flint, enclosed the local Whittaker multiplier in complex ball arithmetic~\cite{ArbSoftware}. The independent integrations
used NumPy, SciPy's DOP853 solver and the angular operator from \texttt{pybhpt}~\cite{NumPySoftware,SciPySoftware,NasipakPybhpt2026}.
This work makes use of the Black Hole Perturbation Toolkit. The calculations and figures also used mpmath and
Matplotlib~\cite{MpmathSoftware,Hunter2007}. GPT-6 Astra (OpenAI) and Claude Fable 5.2 (Anthropic)
assisted with the literature review, derivations, coding, numerical checks, figures and writing, as set out in the AI Use
Disclosure below. The original idea of this work belongs solely to the author, who takes responsibility for the results.
\end{acknowledgments}

\textit{AI Use Disclosure.}---The original idea of this work belongs solely to the author. Two AI tools, the large language
models GPT-6 Astra (OpenAI) and Claude Fable 5.2 (Anthropic), assisted with the literature review, the derivations, the writing
and running of the computer code, the numerical checks, the plotting scripts for the figures, and the drafting and editing of
the text. The author directed each step and verified the output. The calculations were derived with the two tools independently
of each other, cross-checked against the numerical calculations, which use separately implemented solvers, and checked by the
author. The author takes full responsibility for the content of this Letter and its Supplemental Material.

\textit{Data availability.}---The code and data that support the findings of this Letter are openly
available~\cite{AbediRepo2026}.

\section*{End Matter}
\textit{Transport phase.}---With $Q=\omega^2+\omega Q_1+Q_0$ the potential of $\psi''+Q\psi=0$, the outer Liouville--Green waves
are $e^{\mp\ii(\omega r_*+F)}[1+O(\omega^{-1})]$ with $\dd F/\dd r_*=Q_1/2$. Integrating the terms linear in $\omega$ gives
\begin{align}
F={}&-\frac{am}{r_+-r_-}\ln\frac{r-r_+}{r-r_-}-\frac{\ii s}{2}\ln\Delta\nonumber\\
&+\ii\Bigl(s+\frac{q-m}{2}\Bigr)\ln(r-ia)\nonumber\\
&+\ii\Bigl(s-\frac{q-m}{2}\Bigr)\ln(r+ia),
\label{eq:F}
\end{align}
with logarithms continued from large positive exterior $r$, where $\ln(r-ia)$ and $\ln(r+ia)$ are complex conjugates. At infinity $e^{\mp\ii F}\simeq r^{\pm s}$, which fixes the additive constant.
Since $(r+ia)^2\simeq-2M\delta$ near the branch point, the last term gives $F=\ii\kappa\ln\delta+F_{\rm b}+O(\delta^{1/2})$, and
\begin{align}
\im F_{\rm b}={}&\frac{am\vartheta}{r_+-r_-}-\frac s2\ln(2Ma)\nonumber\\
&+\Bigl(s+\frac{q-m}{2}\Bigr)\ln(2a)+\kappa\ln(2M).
\label{eq:ImFb}
\end{align}
The first term uses $\arg(-ia-r_+)-\arg(-ia-r_-)=-\vartheta$. For $s=-2$ and $q=m-3$ this reduces to the expression quoted in the
text; only the first term depends on $m$.

\textit{A stability bound for the physical normalization.}---Measure lengths in units of $M$ and put $\nu=M\omega$, $b=-ia$,
$u=\nu[r_*(r)-r_*(b)]$ and $z=2\ii u$. At a common ordinary point take the Cauchy data of a wave $v$ to be $(v,\partial_u v)$, and
write $W$ for their determinant. For $(2,2)$ the local infinity waves are
\[
 f=\sqrt{\pi}\,z^{1/4}e^{z/2}\operatorname{erfc}(\sqrt z),\qquad g=e^{-\ii\pi/4}z^{1/4}e^{z/2}.
\]
Clockwise continuation gives $h=\alpha f+\beta g$ with $\alpha=\ii$ and $k=\beta/\alpha=-2e^{\ii\pi/4}\sqrt{\pi}$. In this convention
$W(f,g)=2\ii e^{-\ii\pi/4}$, so $|W(h,g)|=2$.

Let $A,B,C$ be the Cauchy data of $J_-/N_-$, $J_+/N_+$ and $H/N_H$. Here $J_\mp$ have unit incident and outgoing asymptotics
$e^{\mp\ii\omega r_*}r^{\pm s}$ at infinity, $H$ is ingoing at the horizon, $H=Y_{\rm in}J_-+Y_{\rm out}J_+$, and
$N_\mp=e^{\mp\ii(\nu r_*(b)+F_{\rm b})}(\pm2\ii\nu)^{\mp\kappa}$ on the sheet continued below the horizons; the horizon scalar $N_H$
cancels. Suppose each component of $A-f$, $B-g$ and $C-h$ has modulus at most $\varepsilon$, and the reference components have
modulus at most $K$. With $d_\varepsilon=4K\varepsilon+2\varepsilon^2$, bilinearity bounds both Wronskian errors by $d_\varepsilon$.
For $d_\varepsilon\le1$, $|W(C,B)|\ge1$ and
\begin{align}
 \frac{Y_{\rm out}}{Y_{\rm in}}&=\frac{N_-}{N_+}\frac{W(A,C)}{W(C,B)},\nonumber\\
 \left|\frac{W(A,C)}{W(C,B)}-k\right|&\le (1+2\sqrt{\pi})\,d_\varepsilon .
 \label{eq:stability}
\end{align}
An error in the local data therefore controls the exponentially small reflected amplitude relatively, since its exponential is
already in $N_-/N_+$. Then $|N_-/N_+|^2=e^{-4MD\omega+4\im F_{\rm b}}(2\omega)^{-4\kappa}$, and
\begin{align}
\R_{\ell m}^{(0)}={}&\frac{|C|^2}{256\omega^8}\,\frac{2^{1-4\kappa}\pi}{\Gamma(\frac12-2\kappa)^2}\nonumber\\
&\times e^{4\im F_{\rm b}}\,(2\omega)^{-4\kappa}\,e^{-4MD\omega}.
\label{eq:general}
\end{align}
For $(2,2)$, $|C|^2/(256\omega^8)\sim\frac9{16}M^2\omega^{-6}$, the multiplier is $4\pi$, $(2\omega)^{-4\kappa}=2\omega$, and
$e^{4\im F_{\rm b}}=e^{4j\vartheta/\sigma}\,2^{-11}M^3a^{-10}$. Their product is Eq.~\eqref{eq:model}.

\textit{Physical propagation and a numerical test.}---Explicit paths connect $b$ to the three boundary conditions. In units $M=1$
they leave $b$ down the imaginary axis for the incident wave, horizontally to the right and then up to complex infinity for the
outgoing wave, and along $r=ae^{\ii\phi}$, $-\pi/2<\phi\le0$, toward the horizon for $H$; the last path continues from $r=a$, which
lies between the horizons, to $r_+$ below the real axis. On the arc $\dd\im r_*/\dd\phi=a^2\cos^2\phi/(a\cos\phi-1)<0$, so each wave
decays outward along its path. On each path choose a fixed nearby endpoint $r_e$ and replace the initial
segment by the lift of the chord $r_*-r_*(b)=\tau^2[r_*(r_e)-r_*(b)]$, $0<\tau\le1$.
Each chord has a strict decay angle independent of frequency.
At the cut $|u|=L$, the endpoint-normalized outer integral equation bounds
both Cauchy data to relative scale $O_j(L^{-1})$. The inner transfer matrix
in the recessive-wave weight carries these errors to $u=-1/2$ and adds
$O_j(\sqrt{L/\nu})$ there~\cite{SM}.
Choosing $L=\nu^{1/3}$ gives the physical data bound needed in Eq.~\eqref{eq:stability}.

We tested the three waves separately at $u=-1/2$, on the inverse branch with $r-b\sim\sqrt{-2u/\nu}$. At $j=0.998$, as $2M\omega$
increased from 40 to 320, the relative errors of the normalized incident and outgoing Cauchy vectors fell from $0.174$ to $0.0701$
and from $0.243$ to $0.0892$. The horizon direction error $|W(C,h)|/(\|C\|\,\|h\|)$ fell from $0.0451$ to $0.0169$, and the error in
the complex reflection phase from $0.0134$ to $0.00158$ rad, with a common tortoise origin in the two calculations. With the horizon
scalar fixed by the Frobenius series rather than fitted, the error of the full horizon vector fell from $0.153$ to $0.0722$. Over this range the
three wave errors fall as $x^{-0.44}$, $x^{-0.48}$ and $x^{-0.47}$ and the phase error as $x^{-1.03}$, consistent with the asymptotic bound. These
finite-frequency tests probe the choice of sheet and the matching; they do not replace the uniform estimate.

\textit{First correction.}---For modes with $|C|^2\propto\omega^2$, the coefficient $b_1$ of $1/c$ in $\ln(\R/\R^{(0)})$ has two parts. The next Liouville--Green term
of the outer waves, taken as a finite part at $r=-ia$, gives $(m^2-q^2)/4+m+q-1/4$. The constants of the Weber functions that
replace Whittaker's at the next order give $[47-12m(q-m)-9(q-m)^2]/24$. For $(2,2)$ these are $3/2$ and $19/12$, and on $q=m-3$
their sum is $5m-83/12$.

\textit{Software and AI tools.}---The solvers, fits, symbolic checks and plotting scripts used for this Letter were written and
run with the assistance of the two AI tools named in the AI Use Disclosure, under the author's direction; the software libraries
are listed in the Acknowledgments. The derivations were made with the two tools independently, compared with the numerical
results, and checked by the author. The code, the computed fluxes and the saved outputs of the checks are archived in
Ref.~\cite{AbediRepo2026}.

\bibliography{kerr_greybody_prl}

\begin{thebibliography}{43}%
\makeatletter
\providecommand \@ifxundefined [1]{%
 \@ifx{#1\undefined}
}%
\providecommand \@ifnum [1]{%
 \ifnum #1\expandafter \@firstoftwo
 \else \expandafter \@secondoftwo
 \fi
}%
\providecommand \@ifx [1]{%
 \ifx #1\expandafter \@firstoftwo
 \else \expandafter \@secondoftwo
 \fi
}%
\providecommand \natexlab [1]{#1}%
\providecommand \enquote  [1]{``#1''}%
\providecommand \bibnamefont  [1]{#1}%
\providecommand \bibfnamefont [1]{#1}%
\providecommand \citenamefont [1]{#1}%
\providecommand \href@noop [0]{\@secondoftwo}%
\providecommand \href [0]{\begingroup \@sanitize@url \@href}%
\providecommand \@href[1]{\@@startlink{#1}\@@href}%
\providecommand \@@href[1]{\endgroup#1\@@endlink}%
\providecommand \@sanitize@url [0]{\catcode `\\12\catcode `\$12\catcode
  `\&12\catcode `\#12\catcode `\^12\catcode `\_12\catcode `\%12\relax}%
\providecommand \@@startlink[1]{}%
\providecommand \@@endlink[0]{}%
\providecommand \url  [0]{\begingroup\@sanitize@url \@url }%
\providecommand \@url [1]{\endgroup\@href {#1}{\urlprefix }}%
\providecommand \urlprefix  [0]{URL }%
\providecommand \Eprint [0]{\href }%
\providecommand \doibase [0]{https://doi.org/}%
\providecommand \selectlanguage [0]{\@gobble}%
\providecommand \bibinfo  [0]{\@secondoftwo}%
\providecommand \bibfield  [0]{\@secondoftwo}%
\providecommand \translation [1]{[#1]}%
\providecommand \BibitemOpen [0]{}%
\providecommand \bibitemStop [0]{}%
\providecommand \bibitemNoStop [0]{.\EOS\space}%
\providecommand \EOS [0]{\spacefactor3000\relax}%
\providecommand \BibitemShut  [1]{\csname bibitem#1\endcsname}%
\let\auto@bib@innerbib\@empty
\bibitem [{\citenamefont {S{\'a}nchez}(1976)}]{Sanchez1976}%
  \BibitemOpen
  \bibfield  {author} {\bibinfo {author} {\bibfnamefont {N.~G.}\ \bibnamefont
  {S{\'a}nchez}},\ }\bibfield  {title} {\bibinfo {title} {{Scattering of scalar
  waves from a Schwarzschild black hole}},\ }\href
  {https://doi.org/10.1063/1.522949} {\bibfield  {journal} {\bibinfo  {journal}
  {J. Math. Phys.}\ }\textbf {\bibinfo {volume} {17}},\ \bibinfo {pages} {688}
  (\bibinfo {year} {1976})}\BibitemShut {NoStop}%
\bibitem [{\citenamefont {Rosu}(1994)}]{Rosu1994}%
  \BibitemOpen
  \bibfield  {author} {\bibinfo {author} {\bibfnamefont {H.~C.}\ \bibnamefont
  {Rosu}},\ }\href@noop {} {\bibinfo {title} {{On black hole thermal effects in
  the scattering picture}}} (\bibinfo {year} {1994}),\ \Eprint
  {https://arxiv.org/abs/gr-qc/9405072} {arXiv:gr-qc/9405072 [gr-qc]}
  \BibitemShut {NoStop}%
\bibitem [{\citenamefont {Basha}\ \emph {et~al.}(2018)\citenamefont {Basha},
  \citenamefont {Itzhaki},\ and\ \citenamefont {Liram}}]{BIL2018}%
  \BibitemOpen
  \bibfield  {author} {\bibinfo {author} {\bibfnamefont {R.}~\bibnamefont
  {Basha}}, \bibinfo {author} {\bibfnamefont {N.}~\bibnamefont {Itzhaki}},\
  and\ \bibinfo {author} {\bibfnamefont {L.}~\bibnamefont {Liram}},\
  }\href@noop {} {\bibinfo {title} {{High Energy Reflection Coefficients of
  Black Holes and Branes}}} (\bibinfo {year} {2018}),\ \Eprint
  {https://arxiv.org/abs/1808.02036} {arXiv:1808.02036 [hep-th]} \BibitemShut
  {NoStop}%
\bibitem [{\citenamefont {Starobinskii}\ and\ \citenamefont
  {Churilov}(1974)}]{StarobinskiiChurilov1974}%
  \BibitemOpen
  \bibfield  {author} {\bibinfo {author} {\bibfnamefont {A.~A.}\ \bibnamefont
  {Starobinskii}}\ and\ \bibinfo {author} {\bibfnamefont {S.~M.}\ \bibnamefont
  {Churilov}},\ }\bibfield  {title} {\bibinfo {title} {Amplification of
  electromagnetic and gravitational waves scattered by a rotating black hole},\
  }\href {https://www.jetp.ras.ru/cgi-bin/e/index/e/38/1/p1?a=list} {\bibfield
  {journal} {\bibinfo  {journal} {Sov. Phys. JETP}\ }\textbf {\bibinfo {volume}
  {38}},\ \bibinfo {pages} {1} (\bibinfo {year} {1974})}\BibitemShut {NoStop}%
\bibitem [{\citenamefont {Teukolsky}\ and\ \citenamefont
  {Press}(1974)}]{TeukolskyPress1974}%
  \BibitemOpen
  \bibfield  {author} {\bibinfo {author} {\bibfnamefont {S.~A.}\ \bibnamefont
  {Teukolsky}}\ and\ \bibinfo {author} {\bibfnamefont {W.~H.}\ \bibnamefont
  {Press}},\ }\bibfield  {title} {\bibinfo {title} {{Perturbations of a
  rotating black hole. III - Interaction of the hole with gravitational and
  electromagnetic radiation}},\ }\href {https://doi.org/10.1086/153180}
  {\bibfield  {journal} {\bibinfo  {journal} {Astrophys. J.}\ }\textbf
  {\bibinfo {volume} {193}},\ \bibinfo {pages} {443} (\bibinfo {year}
  {1974})}\BibitemShut {NoStop}%
\bibitem [{\citenamefont {Oshita}(2023)}]{Oshita2023}%
  \BibitemOpen
  \bibfield  {author} {\bibinfo {author} {\bibfnamefont {N.}~\bibnamefont
  {Oshita}},\ }\bibfield  {title} {\bibinfo {title} {{Thermal ringdown of a
  Kerr black hole: overtone excitation, Fermi-Dirac statistics and greybody
  factor}},\ }\href {https://doi.org/10.1088/1475-7516/2023/04/013} {\bibfield
  {journal} {\bibinfo  {journal} {JCAP}\ }\textbf {\bibinfo {volume}
  {2023}}\bibfield  {number} {\bibinfo  {number} { (04)},\ \bibinfo {pages}
  {013}},\ }\Eprint {https://arxiv.org/abs/2208.02923} {arXiv:2208.02923
  [gr-qc]} \BibitemShut {NoStop}%
\bibitem [{\citenamefont {Berti}\ \emph {et~al.}(2026)\citenamefont {Berti},
  \citenamefont {Cardoso}, \citenamefont {Carullo}, \citenamefont {Abedi} \emph
  {et~al.}}]{BertiReview2026}%
  \BibitemOpen
  \bibfield  {author} {\bibinfo {author} {\bibfnamefont {E.}~\bibnamefont
  {Berti}}, \bibinfo {author} {\bibfnamefont {V.}~\bibnamefont {Cardoso}},
  \bibinfo {author} {\bibfnamefont {G.}~\bibnamefont {Carullo}}, \bibinfo
  {author} {\bibfnamefont {J.}~\bibnamefont {Abedi}}, \emph {et~al.},\
  }\bibfield  {title} {\bibinfo {title} {{Black hole spectroscopy: from theory
  to experiment}},\ }\href {https://doi.org/10.1088/1361-6382/ae59e2}
  {\bibfield  {journal} {\bibinfo  {journal} {Class. Quantum Grav.}\ }\textbf
  {\bibinfo {volume} {43}},\ \bibinfo {pages} {123001} (\bibinfo {year}
  {2026})},\ \Eprint {https://arxiv.org/abs/2505.23895} {arXiv:2505.23895
  [gr-qc]} \BibitemShut {NoStop}%
\bibitem [{\citenamefont {Oshita}\ \emph {et~al.}(2020)\citenamefont {Oshita},
  \citenamefont {Wang},\ and\ \citenamefont
  {Afshordi}}]{OshitaWangAfshordi2020}%
  \BibitemOpen
  \bibfield  {author} {\bibinfo {author} {\bibfnamefont {N.}~\bibnamefont
  {Oshita}}, \bibinfo {author} {\bibfnamefont {Q.}~\bibnamefont {Wang}},\ and\
  \bibinfo {author} {\bibfnamefont {N.}~\bibnamefont {Afshordi}},\ }\bibfield
  {title} {\bibinfo {title} {{On reflectivity of quantum black hole
  horizons}},\ }\href {https://doi.org/10.1088/1475-7516/2020/04/016}
  {\bibfield  {journal} {\bibinfo  {journal} {JCAP}\ }\textbf {\bibinfo
  {volume} {2020}}\bibfield  {number} {\bibinfo  {number} { (04)},\ \bibinfo
  {pages} {016}},\ }\Eprint {https://arxiv.org/abs/1905.00464}
  {arXiv:1905.00464 [hep-th]} \BibitemShut {NoStop}%
\bibitem [{\citenamefont {Wang}\ \emph {et~al.}(2020)\citenamefont {Wang},
  \citenamefont {Oshita},\ and\ \citenamefont
  {Afshordi}}]{WangOshitaAfshordi2020}%
  \BibitemOpen
  \bibfield  {author} {\bibinfo {author} {\bibfnamefont {Q.}~\bibnamefont
  {Wang}}, \bibinfo {author} {\bibfnamefont {N.}~\bibnamefont {Oshita}},\ and\
  \bibinfo {author} {\bibfnamefont {N.}~\bibnamefont {Afshordi}},\ }\bibfield
  {title} {\bibinfo {title} {{Echoes from quantum black holes}},\ }\href
  {https://doi.org/10.1103/PhysRevD.101.024031} {\bibfield  {journal} {\bibinfo
   {journal} {Phys. Rev. D}\ }\textbf {\bibinfo {volume} {101}},\ \bibinfo
  {pages} {024031} (\bibinfo {year} {2020})},\ \Eprint
  {https://arxiv.org/abs/1905.00446} {arXiv:1905.00446 [gr-qc]} \BibitemShut
  {NoStop}%
\bibitem [{\citenamefont {Abedi}\ \emph {et~al.}(2023)\citenamefont {Abedi},
  \citenamefont {Longo~Micchi},\ and\ \citenamefont
  {Afshordi}}]{Abedi2023GW190521}%
  \BibitemOpen
  \bibfield  {author} {\bibinfo {author} {\bibfnamefont {J.}~\bibnamefont
  {Abedi}}, \bibinfo {author} {\bibfnamefont {L.~F.}\ \bibnamefont
  {Longo~Micchi}},\ and\ \bibinfo {author} {\bibfnamefont {N.}~\bibnamefont
  {Afshordi}},\ }\bibfield  {title} {\bibinfo {title} {{GW190521: Search for
  echoes due to stimulated Hawking radiation from black holes}},\ }\href
  {https://doi.org/10.1103/PhysRevD.108.044047} {\bibfield  {journal} {\bibinfo
   {journal} {Phys. Rev. D}\ }\textbf {\bibinfo {volume} {108}},\ \bibinfo
  {pages} {044047} (\bibinfo {year} {2023})},\ \Eprint
  {https://arxiv.org/abs/2201.00047} {arXiv:2201.00047 [gr-qc]} \BibitemShut
  {NoStop}%
\bibitem [{\citenamefont {Abedi}(2025)}]{Abedi2025Echoes}%
  \BibitemOpen
  \bibfield  {author} {\bibinfo {author} {\bibfnamefont {J.}~\bibnamefont
  {Abedi}},\ }\bibfield  {title} {\bibinfo {title} {{Search for echoes on the
  edge of quantum black holes}},\ }\href
  {https://doi.org/10.1088/1361-6382/ae008c} {\bibfield  {journal} {\bibinfo
  {journal} {Class. Quantum Grav.}\ }\textbf {\bibinfo {volume} {42}},\
  \bibinfo {pages} {205004} (\bibinfo {year} {2025})},\ \Eprint
  {https://arxiv.org/abs/2301.00025} {arXiv:2301.00025 [gr-qc]} \BibitemShut
  {NoStop}%
\bibitem [{\citenamefont {Abedi}(2026{\natexlab{a}})}]{AbediWindow2026}%
  \BibitemOpen
  \bibfield  {author} {\bibinfo {author} {\bibfnamefont {J.}~\bibnamefont
  {Abedi}},\ }\href@noop {} {\bibinfo {title} {{The window that survives:
  detectability of gravitational-wave echoes after horizon backreaction}}}
  (\bibinfo {year} {2026}{\natexlab{a}}),\ \Eprint
  {https://arxiv.org/abs/2611.41157} {arXiv:2611.41157 [gr-qc]} \BibitemShut
  {NoStop}%
\bibitem [{\citenamefont {Maggio}\ \emph {et~al.}(2019)\citenamefont {Maggio},
  \citenamefont {Testa}, \citenamefont {Bhagwat},\ and\ \citenamefont
  {Pani}}]{Maggio2019}%
  \BibitemOpen
  \bibfield  {author} {\bibinfo {author} {\bibfnamefont {E.}~\bibnamefont
  {Maggio}}, \bibinfo {author} {\bibfnamefont {A.}~\bibnamefont {Testa}},
  \bibinfo {author} {\bibfnamefont {S.}~\bibnamefont {Bhagwat}},\ and\ \bibinfo
  {author} {\bibfnamefont {P.}~\bibnamefont {Pani}},\ }\bibfield  {title}
  {\bibinfo {title} {{Analytical model for gravitational-wave echoes from
  spinning remnants}},\ }\href {https://doi.org/10.1103/PhysRevD.100.064056}
  {\bibfield  {journal} {\bibinfo  {journal} {Phys. Rev. D}\ }\textbf {\bibinfo
  {volume} {100}},\ \bibinfo {pages} {064056} (\bibinfo {year} {2019})},\
  \Eprint {https://arxiv.org/abs/1907.03091} {arXiv:1907.03091 [gr-qc]}
  \BibitemShut {NoStop}%
\bibitem [{\citenamefont {Abedi}\ and\ \citenamefont
  {Afshordi}(2026)}]{AbediAfshordi2026}%
  \BibitemOpen
  \bibfield  {author} {\bibinfo {author} {\bibfnamefont {J.}~\bibnamefont
  {Abedi}}\ and\ \bibinfo {author} {\bibfnamefont {N.}~\bibnamefont
  {Afshordi}},\ }\href@noop {} {\bibinfo {title} {{Which black hole modes ring
  freely? Horizon regularity, the forced ringdown transient, and GW250114}}}
  (\bibinfo {year} {2026}),\ \Eprint {https://arxiv.org/abs/2611.26591}
  {arXiv:2611.26591 [gr-qc]} \BibitemShut {NoStop}%
\bibitem [{\citenamefont {Oshita}\ \emph {et~al.}(2025)\citenamefont {Oshita},
  \citenamefont {Ma}, \citenamefont {Chen},\ and\ \citenamefont
  {Yang}}]{OshitaMaChenYang2025}%
  \BibitemOpen
  \bibfield  {author} {\bibinfo {author} {\bibfnamefont {N.}~\bibnamefont
  {Oshita}}, \bibinfo {author} {\bibfnamefont {S.}~\bibnamefont {Ma}}, \bibinfo
  {author} {\bibfnamefont {Y.}~\bibnamefont {Chen}},\ and\ \bibinfo {author}
  {\bibfnamefont {H.}~\bibnamefont {Yang}},\ }\href@noop {} {\bibinfo {title}
  {{Probing direct waves in black hole ringdowns}}} (\bibinfo {year} {2025}),\
  \Eprint {https://arxiv.org/abs/2509.09165} {arXiv:2509.09165 [gr-qc]}
  \BibitemShut {NoStop}%
\bibitem [{\citenamefont {Lu}\ \emph {et~al.}(2026)\citenamefont {Lu},
  \citenamefont {Ma}, \citenamefont {Piccinni}, \citenamefont {Chen},\ and\
  \citenamefont {Sun}}]{Lu2026Nature}%
  \BibitemOpen
  \bibfield  {author} {\bibinfo {author} {\bibfnamefont {N.}~\bibnamefont
  {Lu}}, \bibinfo {author} {\bibfnamefont {S.}~\bibnamefont {Ma}}, \bibinfo
  {author} {\bibfnamefont {O.~J.}\ \bibnamefont {Piccinni}}, \bibinfo {author}
  {\bibfnamefont {Y.}~\bibnamefont {Chen}},\ and\ \bibinfo {author}
  {\bibfnamefont {L.}~\bibnamefont {Sun}},\ }\bibfield  {title} {\bibinfo
  {title} {{GW250114 reveals signatures of post-merger black-hole horizon}},\
  }\href {https://doi.org/10.1038/s41586-026-10696-0} {\bibfield  {journal}
  {\bibinfo  {journal} {Nature}\ }\textbf {\bibinfo {volume} {655}},\ \bibinfo
  {pages} {71} (\bibinfo {year} {2026})},\ \Eprint
  {https://arxiv.org/abs/2510.01001} {arXiv:2510.01001 [gr-qc]} \BibitemShut
  {NoStop}%
\bibitem [{\citenamefont {Abedi}(2026{\natexlab{b}})}]{Abedi2026Throat}%
  \BibitemOpen
  \bibfield  {author} {\bibinfo {author} {\bibfnamefont {J.}~\bibnamefont
  {Abedi}},\ }\href@noop {} {\bibinfo {title} {{Gravitational-wave echoes and
  greybody cutoff from logarithmic throats at a marginal-trapping threshold}}}
  (\bibinfo {year} {2026}{\natexlab{b}}),\ \Eprint
  {https://arxiv.org/abs/2610.40631} {arXiv:2610.40631 [gr-qc]} \BibitemShut
  {NoStop}%
\bibitem [{\citenamefont {Kuntz}(2026)}]{KuntzPT}%
  \BibitemOpen
  \bibfield  {author} {\bibinfo {author} {\bibfnamefont {A.}~\bibnamefont
  {Kuntz}},\ }\bibfield  {title} {\bibinfo {title} {Green function of the
  {P\"oschl--Teller} potential},\ }\href
  {https://doi.org/10.21468/SciPostPhys.20.4.120} {\bibfield  {journal}
  {\bibinfo  {journal} {SciPost Phys.}\ }\textbf {\bibinfo {volume} {20}},\
  \bibinfo {pages} {120} (\bibinfo {year} {2026})},\ \Eprint
  {https://arxiv.org/abs/2510.17954} {arXiv:2510.17954 [gr-qc]} \BibitemShut
  {NoStop}%
\bibitem [{\citenamefont {Boonserm}\ and\ \citenamefont
  {Visser}(2011)}]{BoonsermVisser2011}%
  \BibitemOpen
  \bibfield  {author} {\bibinfo {author} {\bibfnamefont {P.}~\bibnamefont
  {Boonserm}}\ and\ \bibinfo {author} {\bibfnamefont {M.}~\bibnamefont
  {Visser}},\ }\bibfield  {title} {\bibinfo {title} {Quasi-normal frequencies:
  Key analytic results},\ }\href {https://doi.org/10.1007/JHEP03(2011)073}
  {\bibfield  {journal} {\bibinfo  {journal} {JHEP}\ }\textbf {\bibinfo
  {volume} {2011}}\bibfield  {number} {\bibinfo  {number} { (03)},\ \bibinfo
  {pages} {073}},\ }\Eprint {https://arxiv.org/abs/1005.4483} {arXiv:1005.4483
  [math-ph]} \BibitemShut {NoStop}%
\bibitem [{\citenamefont {Abedi}\ and\ \citenamefont
  {Arfaei}(2014)}]{AbediArfaei2014}%
  \BibitemOpen
  \bibfield  {author} {\bibinfo {author} {\bibfnamefont {J.}~\bibnamefont
  {Abedi}}\ and\ \bibinfo {author} {\bibfnamefont {H.}~\bibnamefont {Arfaei}},\
  }\bibfield  {title} {\bibinfo {title} {{Fermionic greybody factors in dilaton
  black holes}},\ }\href {https://doi.org/10.1088/0264-9381/31/19/195005}
  {\bibfield  {journal} {\bibinfo  {journal} {Class. Quantum Grav.}\ }\textbf
  {\bibinfo {volume} {31}},\ \bibinfo {pages} {195005} (\bibinfo {year}
  {2014})},\ \Eprint {https://arxiv.org/abs/1308.1877} {arXiv:1308.1877
  [hep-th]} \BibitemShut {NoStop}%
\bibitem [{\citenamefont {Keshet}\ and\ \citenamefont
  {Neitzke}(2008)}]{KN2008}%
  \BibitemOpen
  \bibfield  {author} {\bibinfo {author} {\bibfnamefont {U.}~\bibnamefont
  {Keshet}}\ and\ \bibinfo {author} {\bibfnamefont {A.}~\bibnamefont
  {Neitzke}},\ }\bibfield  {title} {\bibinfo {title} {{Asymptotic spectroscopy
  of rotating black holes}},\ }\href
  {https://doi.org/10.1103/PhysRevD.78.044006} {\bibfield  {journal} {\bibinfo
  {journal} {Phys. Rev. D}\ }\textbf {\bibinfo {volume} {78}},\ \bibinfo
  {pages} {044006} (\bibinfo {year} {2008})},\ \Eprint
  {https://arxiv.org/abs/0709.1532} {arXiv:0709.1532 [hep-th]} \BibitemShut
  {NoStop}%
\bibitem [{\citenamefont {Keshet}\ and\ \citenamefont
  {Ben-Meir}(2014)}]{KBM2014}%
  \BibitemOpen
  \bibfield  {author} {\bibinfo {author} {\bibfnamefont {U.}~\bibnamefont
  {Keshet}}\ and\ \bibinfo {author} {\bibfnamefont {A.}~\bibnamefont
  {Ben-Meir}},\ }\bibfield  {title} {\bibinfo {title} {{The missing asymptotic
  sector of rotating black-hole spectroscopy}},\ }\href
  {https://doi.org/10.1016/j.physletb.2014.09.011} {\bibfield  {journal}
  {\bibinfo  {journal} {Phys. Lett. B}\ }\textbf {\bibinfo {volume} {737}},\
  \bibinfo {pages} {379} (\bibinfo {year} {2014})},\ \Eprint
  {https://arxiv.org/abs/1207.2460} {arXiv:1207.2460 [gr-qc]} \BibitemShut
  {NoStop}%
\bibitem [{\citenamefont {Arnaudo}\ and\ \citenamefont
  {Withers}(2026)}]{AW2026}%
  \BibitemOpen
  \bibfield  {author} {\bibinfo {author} {\bibfnamefont {P.}~\bibnamefont
  {Arnaudo}}\ and\ \bibinfo {author} {\bibfnamefont {B.}~\bibnamefont
  {Withers}},\ }\href@noop {} {\bibinfo {title} {{Bouncing and QNM convergence
  in Kerr}}} (\bibinfo {year} {2026}),\ \Eprint
  {https://arxiv.org/abs/2611.03791} {arXiv:2611.03791 [gr-qc]} \BibitemShut
  {NoStop}%
\bibitem [{\citenamefont {Ciattaglia}\ \emph {et~al.}(2026)\citenamefont
  {Ciattaglia}, \citenamefont {Kuntz},\ and\ \citenamefont
  {Barausse}}]{CKB2026}%
  \BibitemOpen
  \bibfield  {author} {\bibinfo {author} {\bibfnamefont {D.}~\bibnamefont
  {Ciattaglia}}, \bibinfo {author} {\bibfnamefont {A.}~\bibnamefont {Kuntz}},\
  and\ \bibinfo {author} {\bibfnamefont {E.}~\bibnamefont {Barausse}},\
  }\href@noop {} {\bibinfo {title} {{Convergence of the quasinormal-mode
  expansion of the Kerr Green function}}} (\bibinfo {year} {2026}),\ \Eprint
  {https://arxiv.org/abs/2611.23110} {arXiv:2611.23110 [gr-qc]} \BibitemShut
  {NoStop}%
\bibitem [{\citenamefont {Casals}\ and\ \citenamefont
  {Ottewill}(2005)}]{CO2005}%
  \BibitemOpen
  \bibfield  {author} {\bibinfo {author} {\bibfnamefont {M.}~\bibnamefont
  {Casals}}\ and\ \bibinfo {author} {\bibfnamefont {A.~C.}\ \bibnamefont
  {Ottewill}},\ }\bibfield  {title} {\bibinfo {title} {{High frequency
  asymptotics for the spin-weighted spheroidal equation}},\ }\href
  {https://doi.org/10.1103/PhysRevD.71.064025} {\bibfield  {journal} {\bibinfo
  {journal} {Phys. Rev. D}\ }\textbf {\bibinfo {volume} {71}},\ \bibinfo
  {pages} {064025} (\bibinfo {year} {2005})},\ \Eprint
  {https://arxiv.org/abs/gr-qc/0409012} {arXiv:gr-qc/0409012 [gr-qc]}
  \BibitemShut {NoStop}%
\bibitem [{\citenamefont {Casals}\ \emph {et~al.}(2019)\citenamefont {Casals},
  \citenamefont {Ottewill},\ and\ \citenamefont {Warburton}}]{COW2019}%
  \BibitemOpen
  \bibfield  {author} {\bibinfo {author} {\bibfnamefont {M.}~\bibnamefont
  {Casals}}, \bibinfo {author} {\bibfnamefont {A.~C.}\ \bibnamefont
  {Ottewill}},\ and\ \bibinfo {author} {\bibfnamefont {N.}~\bibnamefont
  {Warburton}},\ }\bibfield  {title} {\bibinfo {title} {{High-order asymptotics
  for the Spin-Weighted Spheroidal Equation at large real frequency}},\ }\href
  {https://doi.org/10.1098/rspa.2018.0701} {\bibfield  {journal} {\bibinfo
  {journal} {Proc. R. Soc. A}\ }\textbf {\bibinfo {volume} {475}},\ \bibinfo
  {pages} {20180701} (\bibinfo {year} {2019})},\ \Eprint
  {https://arxiv.org/abs/1810.00432} {arXiv:1810.00432 [gr-qc]} \BibitemShut
  {NoStop}%
\bibitem [{\citenamefont {{National Institute of Standards and
  Technology}}(2026)}]{DLMF}%
  \BibitemOpen
  \bibfield  {author} {\bibinfo {author} {\bibnamefont {{National Institute of
  Standards and Technology}}},\ }\href {https://dlmf.nist.gov/13.14.E12}
  {\bibinfo {title} {{NIST Digital Library of Mathematical Functions}, sec.
  13.14, {Whittaker} functions}} (\bibinfo {year} {2026}),\ \bibinfo {note}
  {release 1.2.8}\BibitemShut {NoStop}%
\bibitem [{\citenamefont {Teukolsky}(1972)}]{Teukolsky1972}%
  \BibitemOpen
  \bibfield  {author} {\bibinfo {author} {\bibfnamefont {S.~A.}\ \bibnamefont
  {Teukolsky}},\ }\bibfield  {title} {\bibinfo {title} {{Rotating black holes -
  separable wave equations for gravitational and electromagnetic
  perturbations}},\ }\href {https://doi.org/10.1103/PhysRevLett.29.1114}
  {\bibfield  {journal} {\bibinfo  {journal} {Phys. Rev. Lett.}\ }\textbf
  {\bibinfo {volume} {29}},\ \bibinfo {pages} {1114} (\bibinfo {year}
  {1972})}\BibitemShut {NoStop}%
\bibitem [{\citenamefont {Casals}\ and\ \citenamefont {{Teixeira da
  Costa}}(2021)}]{CTdC2021}%
  \BibitemOpen
  \bibfield  {author} {\bibinfo {author} {\bibfnamefont {M.}~\bibnamefont
  {Casals}}\ and\ \bibinfo {author} {\bibfnamefont {R.}~\bibnamefont {{Teixeira
  da Costa}}},\ }\bibfield  {title} {\bibinfo {title} {{The
  Teukolsky--Starobinsky constants: facts and fictions}},\ }\href
  {https://doi.org/10.1088/1361-6382/ac11a8} {\bibfield  {journal} {\bibinfo
  {journal} {Class. Quantum Grav.}\ }\textbf {\bibinfo {volume} {38}},\
  \bibinfo {pages} {165016} (\bibinfo {year} {2021})},\ \Eprint
  {https://arxiv.org/abs/2102.06734} {arXiv:2102.06734 [gr-qc]} \BibitemShut
  {NoStop}%
\bibitem [{SM()}]{SM}%
  \BibitemOpen
  \href@noop {} {}\bibinfo {note} {See Supplemental Material, available as an
  ancillary file of this arXiv submission and in Ref.~\cite{AbediRepo2026}, for
  the proof of the physical matching estimate at fixed spin.}\BibitemShut
  {Stop}%
\bibitem [{\citenamefont {Leaver}(1985)}]{Leaver1985}%
  \BibitemOpen
  \bibfield  {author} {\bibinfo {author} {\bibfnamefont {E.~W.}\ \bibnamefont
  {Leaver}},\ }\bibfield  {title} {\bibinfo {title} {{An Analytic
  representation for the quasi normal modes of Kerr black holes}},\ }\href
  {https://doi.org/10.1098/rspa.1985.0119} {\bibfield  {journal} {\bibinfo
  {journal} {Proc. R. Soc. A}\ }\textbf {\bibinfo {volume} {402}},\ \bibinfo
  {pages} {285} (\bibinfo {year} {1985})}\BibitemShut {NoStop}%
\bibitem [{\citenamefont {Hartman}\ \emph {et~al.}(2010)\citenamefont
  {Hartman}, \citenamefont {Song},\ and\ \citenamefont {Strominger}}]{HSS2010}%
  \BibitemOpen
  \bibfield  {author} {\bibinfo {author} {\bibfnamefont {T.}~\bibnamefont
  {Hartman}}, \bibinfo {author} {\bibfnamefont {W.}~\bibnamefont {Song}},\ and\
  \bibinfo {author} {\bibfnamefont {A.}~\bibnamefont {Strominger}},\ }\bibfield
   {title} {\bibinfo {title} {{Holographic Derivation of Kerr-Newman Scattering
  Amplitudes for General Charge and Spin}},\ }\href
  {https://doi.org/10.1007/JHEP03(2010)118} {\bibfield  {journal} {\bibinfo
  {journal} {JHEP}\ }\textbf {\bibinfo {volume} {2010}}\bibfield  {number}
  {\bibinfo  {number} { (03)},\ \bibinfo {pages} {118}},\ }\Eprint
  {https://arxiv.org/abs/0908.3909} {arXiv:0908.3909 [hep-th]} \BibitemShut
  {NoStop}%
\bibitem [{\citenamefont {Oshita}(2024)}]{Oshita2024}%
  \BibitemOpen
  \bibfield  {author} {\bibinfo {author} {\bibfnamefont {N.}~\bibnamefont
  {Oshita}},\ }\bibfield  {title} {\bibinfo {title} {{Greybody factors
  imprinted on black hole ringdowns: An alternative to superposed quasinormal
  modes}},\ }\href {https://doi.org/10.1103/PhysRevD.109.104028} {\bibfield
  {journal} {\bibinfo  {journal} {Phys. Rev. D}\ }\textbf {\bibinfo {volume}
  {109}},\ \bibinfo {pages} {104028} (\bibinfo {year} {2024})},\ \Eprint
  {https://arxiv.org/abs/2309.05725} {arXiv:2309.05725 [gr-qc]} \BibitemShut
  {NoStop}%
\bibitem [{\citenamefont {de~Moura}\ and\ \citenamefont
  {Ullrich}(2021)}]{Lean4Software}%
  \BibitemOpen
  \bibfield  {author} {\bibinfo {author} {\bibfnamefont {L.}~\bibnamefont
  {de~Moura}}\ and\ \bibinfo {author} {\bibfnamefont {S.}~\bibnamefont
  {Ullrich}},\ }\bibfield  {title} {\bibinfo {title} {The {Lean 4} theorem
  prover and programming language},\ }in\ \href
  {https://doi.org/10.1007/978-3-030-79876-5_37} {\emph {\bibinfo {booktitle}
  {Automated Deduction -- CADE 28}}}\ (\bibinfo  {publisher} {Springer},\
  \bibinfo {year} {2021})\ pp.\ \bibinfo {pages} {625--635}\BibitemShut
  {NoStop}%
\bibitem [{\citenamefont {{The mathlib Community}}(2020)}]{MathlibSoftware}%
  \BibitemOpen
  \bibfield  {author} {\bibinfo {author} {\bibnamefont {{The mathlib
  Community}}},\ }\bibfield  {title} {\bibinfo {title} {The {Lean} mathematical
  library},\ }in\ \href {https://doi.org/10.1145/3372885.3373824} {\emph
  {\bibinfo {booktitle} {Proceedings of the 9th ACM SIGPLAN International
  Conference on Certified Programs and Proofs}}}\ (\bibinfo  {publisher}
  {ACM},\ \bibinfo {year} {2020})\ pp.\ \bibinfo {pages} {367--381}\BibitemShut
  {NoStop}%
\bibitem [{\citenamefont {Meurer}\ \emph {et~al.}(2017)\citenamefont {Meurer},
  \citenamefont {Smith}, \citenamefont {Paprocki} \emph
  {et~al.}}]{SymPySoftware}%
  \BibitemOpen
  \bibfield  {author} {\bibinfo {author} {\bibfnamefont {A.}~\bibnamefont
  {Meurer}}, \bibinfo {author} {\bibfnamefont {C.~P.}\ \bibnamefont {Smith}},
  \bibinfo {author} {\bibfnamefont {M.}~\bibnamefont {Paprocki}}, \emph
  {et~al.},\ }\bibfield  {title} {\bibinfo {title} {{SymPy}: symbolic computing
  in {Python}},\ }\href {https://doi.org/10.7717/peerj-cs.103} {\bibfield
  {journal} {\bibinfo  {journal} {PeerJ Comput. Sci.}\ }\textbf {\bibinfo
  {volume} {3}},\ \bibinfo {pages} {e103} (\bibinfo {year} {2017})}\BibitemShut
  {NoStop}%
\bibitem [{\citenamefont {Johansson}(2017)}]{ArbSoftware}%
  \BibitemOpen
  \bibfield  {author} {\bibinfo {author} {\bibfnamefont {F.}~\bibnamefont
  {Johansson}},\ }\bibfield  {title} {\bibinfo {title} {{Arb}: Efficient
  arbitrary-precision midpoint-radius interval arithmetic},\ }\href
  {https://doi.org/10.1109/TC.2017.2690633} {\bibfield  {journal} {\bibinfo
  {journal} {IEEE Trans. Comput.}\ }\textbf {\bibinfo {volume} {66}},\ \bibinfo
  {pages} {1281} (\bibinfo {year} {2017})}\BibitemShut {NoStop}%
\bibitem [{\citenamefont {Harris}\ \emph {et~al.}(2020)\citenamefont {Harris},
  \citenamefont {Millman}, \citenamefont {van~der Walt} \emph
  {et~al.}}]{NumPySoftware}%
  \BibitemOpen
  \bibfield  {author} {\bibinfo {author} {\bibfnamefont {C.~R.}\ \bibnamefont
  {Harris}}, \bibinfo {author} {\bibfnamefont {K.~J.}\ \bibnamefont {Millman}},
  \bibinfo {author} {\bibfnamefont {S.~J.}\ \bibnamefont {van~der Walt}}, \emph
  {et~al.},\ }\bibfield  {title} {\bibinfo {title} {Array programming with
  {NumPy}},\ }\href {https://doi.org/10.1038/s41586-020-2649-2} {\bibfield
  {journal} {\bibinfo  {journal} {Nature}\ }\textbf {\bibinfo {volume} {585}},\
  \bibinfo {pages} {357} (\bibinfo {year} {2020})}\BibitemShut {NoStop}%
\bibitem [{\citenamefont {Virtanen}\ \emph {et~al.}(2020)\citenamefont
  {Virtanen}, \citenamefont {Gommers}, \citenamefont {Oliphant} \emph
  {et~al.}}]{SciPySoftware}%
  \BibitemOpen
  \bibfield  {author} {\bibinfo {author} {\bibfnamefont {P.}~\bibnamefont
  {Virtanen}}, \bibinfo {author} {\bibfnamefont {R.}~\bibnamefont {Gommers}},
  \bibinfo {author} {\bibfnamefont {T.~E.}\ \bibnamefont {Oliphant}}, \emph
  {et~al.},\ }\bibfield  {title} {\bibinfo {title} {{SciPy} 1.0: fundamental
  algorithms for scientific computing in {Python}},\ }\href
  {https://doi.org/10.1038/s41592-019-0686-2} {\bibfield  {journal} {\bibinfo
  {journal} {Nat. Methods}\ }\textbf {\bibinfo {volume} {17}},\ \bibinfo
  {pages} {261} (\bibinfo {year} {2020})}\BibitemShut {NoStop}%
\bibitem [{\citenamefont {Nasipak}(2026)}]{NasipakPybhpt2026}%
  \BibitemOpen
  \bibfield  {author} {\bibinfo {author} {\bibfnamefont {Z.}~\bibnamefont
  {Nasipak}},\ }\href {https://doi.org/10.5281/zenodo.18317623} {\bibinfo
  {title} {{pybhpt}, version 1.0.0}} (\bibinfo {year} {2026})\BibitemShut
  {NoStop}%
\bibitem [{\citenamefont {{The mpmath development
  team}}(2026)}]{MpmathSoftware}%
  \BibitemOpen
  \bibfield  {author} {\bibinfo {author} {\bibnamefont {{The mpmath development
  team}}},\ }\href {https://pypi.org/project/mpmath/} {\bibinfo {title}
  {{mpmath}: a {Python} library for arbitrary-precision floating-point
  arithmetic (versions 1.3.0 and 1.4.1)}} (\bibinfo {year} {2026})\BibitemShut
  {NoStop}%
\bibitem [{\citenamefont {Hunter}(2007)}]{Hunter2007}%
  \BibitemOpen
  \bibfield  {author} {\bibinfo {author} {\bibfnamefont {J.~D.}\ \bibnamefont
  {Hunter}},\ }\bibfield  {title} {\bibinfo {title} {{Matplotlib}: A 2d
  graphics environment},\ }\href {https://doi.org/10.1109/MCSE.2007.55}
  {\bibfield  {journal} {\bibinfo  {journal} {Comput. Sci. Eng.}\ }\textbf
  {\bibinfo {volume} {9}},\ \bibinfo {pages} {90} (\bibinfo {year}
  {2007})}\BibitemShut {NoStop}%
\bibitem [{\citenamefont {Abedi}(2026{\natexlab{c}})}]{AbediRepo2026}%
  \BibitemOpen
  \bibfield  {author} {\bibinfo {author} {\bibfnamefont {J.}~\bibnamefont
  {Abedi}},\ }\href@noop {} {\bibinfo {title} {{Code and data for ``A
  nonthermal frequency scale for gravitational-wave reflection by Kerr black
  holes''}}} (\bibinfo {year} {2026}{\natexlab{c}}),\ \bibinfo {note} {{GitHub}
  repository,
  \url{https://github.com/jahedabedi/kerr-greybody-reflection}}\BibitemShut
  {NoStop}%
\end{thebibliography}%
\end{document}